\documentclass[conference,letterpaper,10pt]{IEEEtran}
\usepackage{iftex}
\ifPDFTeX
  \usepackage[utf8]{inputenc}
  \usepackage[T1]{fontenc}
\else
  \usepackage{fontspec}
\fi
\usepackage{graphicx}
\graphicspath{{figs/}}
\makeatletter\def\input@path{{src/}}\makeatother % section files live in src/
\usepackage{booktabs}
\usepackage{array}
\usepackage{tabularx}
\usepackage{multirow}
\usepackage{textcomp}
\usepackage{url}
\usepackage{cite}
\usepackage[nopatch=eqnum]{microtype}

\makeatletter
\def\ps@IEEEtitlepagestyle{\def\@oddfoot{\hfil\thepage\hfil}\def\@evenfoot{\hfil\thepage\hfil}\def\@oddhead{}\def\@evenhead{}}
\makeatother

\begin{document}

\title{Limits of Architecture-Level Metrics for Characterizing OS Behavior in SPEC CPU2026 and CPU2017}

\author{
\IEEEauthorblockN{Shafayat Mowla Anik\textsuperscript{\dag}, Dazhi Yang\textsuperscript{*}, Jeeho Ryoo\textsuperscript{*}, Byeong Kil Lee\textsuperscript{\dag}}
\IEEEauthorblockA{\textsuperscript{\dag}\textit{University of Colorado Colorado Springs, Colorado Springs, CO, USA}\\
Email: \{sanik, blee\}@uccs.edu}
\IEEEauthorblockA{\textsuperscript{*}\textit{Fairleigh Dickinson University, NJ, USA}\\
Email: d.yang@student.fdu.edu, j.ryoo@fdu.edu}
}

\maketitle
\pagestyle{plain}

\begin{abstract}
SPEC CPU2026 replaces SPEC CPU2017 as the standard benchmark suite for processor and system evaluation, and the CPU2026 studies to date characterize it with architecture-level metrics such as cache and translation lookaside buffer (TLB) misses, branch behavior, and memory traffic, but none reports operating system (OS) events per benchmark. We characterize 52 CPU2026 and 43 CPU2017 benchmarks at both levels on the same runs, collecting 33 core, uncore, and OS events with Linux perf on Intel Skylake nodes of a production cluster, without root access and with one counter group per run. Of the eight OS events available without root, page faults vary with the workload by more than four orders of magnitude per instruction, scheduling events occur at near-constant background rates, and alignment and emulation faults do not occur. Architecture-level metrics provide limited predictive power for page-fault intensity (with Spearman correlations between page-fault intensity and individual architecture metrics of $\rho \le 0.61$ for CPU2017 and $\le 0.67$ for CPU2026), and benchmarks that are nearest neighbors in architecture metrics differ by up to 101$\times$ in page faults per instruction. Subsets selected on architecture metrics, including subsets selected with principal component analysis (PCA) as in prior CPU2026 work, reproduce the suite mean of the architecture metrics considerably better than random subsets but that of page-fault intensity no better than random subsets. The contributions are this cross-layer analysis, an architecture- and OS-level characterization of both suites, and a suite-level comparison of CPU2017 and CPU2026.
\end{abstract}


\section{Introduction}
\label{sec:intro}

SPEC CPU is the most widely used benchmark suite in processor, compiler, and system research~\cite{citron2003misspeculation,amaral2018alberta,navarro2019memory}. CPU2026 succeeds CPU2017 after nine years, replaces most of its workloads, and adds application domains such as Python interpretation, database engines, network simulation, and machine-learning inference~\cite{bucek2018spec2017,spec2026next}. Each new suite is followed by workload characterization, which identifies the parts of the system that each benchmark stresses, the redundancy among benchmarks, and small subsets that represent the suite in simulation and design studies~\cite{phansalkar2005similarity,phansalkar2007,panda2018wait,limaye2018spec}. The characterizations of CPU2026 published to date take this approach at the architecture level, with metrics such as instruction mix, cache and translation lookaside buffer (TLB) misses, branch behavior, and dynamic random-access memory (DRAM) traffic~\cite{spec2026next,li2026spec,kashyap2026epyc,alotoom2026fidelity,son2026llcdram}.

SPEC CPU is also used to evaluate operating system (OS) and virtual-memory mechanisms, such as page sizes, huge-page management, and memory allocation~\cite{korn2007pagesize,mccurdy2008tlb,li2026spec,kwon2016ingens,panwar2019hawkeye,panwar2018hugepages}. Such studies select benchmarks, or representative subsets, from architecture-level characterizations. This selection assumes that architecture-level behavior also reflects OS-level behavior, such as page faults and scheduling activity. The assumption has not been tested, because no characterization of CPU2017 or CPU2026 reports OS events per benchmark and no study has measured the two levels on the same runs.

This paper measures architecture-level and OS-level events on the same runs of both suites and addresses three questions. The first is how the benchmarks behave at the OS level, the second is whether architecture metrics predict that behavior well enough to select representative benchmarks for OS studies, and the third is how CPU2026 differs from CPU2017 once the different mix of integer and floating-point benchmarks is taken into account. The measurements are collected on a production cluster without root access, where only three general-purpose counters are available, so each run collects one counter group. The analysis relates eleven architecture metrics to the eight OS events that Linux exposes without privileges, evaluates representative subsets against random subsets of the same size, and compares the two suites within each sub-suite.

The contributions of this paper are as follows:
\begin{itemize}
\item A cross-layer analysis of whether architecture metrics predict OS behavior and preserve it in representative subsets.
\item An architecture- and OS-level characterization of all 95 CPU2017 and CPU2026 benchmarks on the same runs.
\item A suite-level comparison of CPU2017 and CPU2026 within each sub-suite, including how much of each suite's behavior the other covers.
\end{itemize}

Section~\ref{sec:background} provides background on CPU2026 and workload characterization, and Section~\ref{sec:method} describes the methodology. Sections~\ref{sec:arch} to~\ref{sec:crosslayer} present the architecture-level, OS-level, and cross-layer results. Section~\ref{sec:compare} compares the two suites as a whole, Section~\ref{sec:related} reviews related work, and Section~\ref{sec:conclusion} concludes.

\section{Background}
\label{sec:background}

\subsection{SPEC CPU2026}
\label{sec:bg-suites}

SPEC replaces its CPU suite as applications, compilers, and processors evolve, and CPU2026 succeeds CPU2017, which itself succeeded CPU2006 in 2017~\cite{bucek2018spec2017,spec2026next}. SPEC selected the CPU2026 benchmarks through an open search program that integrated 24 of 33 candidate applications, most of them derived from real applications and open-source projects~\cite{specdocs2026}. Of the 52 benchmarks, 38 have not appeared in any earlier SPEC CPU suite and 14 are updated versions of earlier ones~\cite{specdocs2026}. Prior work relates the new suite to the growth of machine-learning, cloud, and AI services, which keep general-purpose CPUs critical for latency-sensitive work~\cite{li2026spec}.

Both suites consist of integer (INT) and floating-point (FP) benchmarks, each in a rate version, which measures throughput with independent copies, and a speed version, which times a single copy that may use multiple threads. CPU2017 has 43 benchmarks (10 INT rate, 10 INT speed, 13 FP rate, and 10 FP speed), and CPU2026 has 52 (14 INT rate, 13 INT speed, 12 FP rate, and 13 FP speed)~\cite{bucek2018spec2017,specdocs2026}. Rate benchmarks are numbered in the 7xx range with suffix \_r and speed benchmarks in the 8xx range with suffix \_s. Most appear as a rate/speed pair that shares a name and most source code, e.g., 727.cppcheck\_r and 827.cppcheck\_s, and the other 24, such as 854.graph500\_s, appear in only one suite. Fourteen CPU2026 benchmarks keep the name of a CPU2017 program, namely 710.omnetpp\_r, 721.gcc\_r, 821.gcc\_s, and 801.xz\_s among INT and 709.cactus\_r, 809.cactus\_s, 749.fotonik3d\_r, 849.fotonik3d\_s, 782.lbm\_r, 816.nab\_s, 857.namd\_s, 765.roms\_r, and 865.roms\_s among FP, but their source code and inputs are new.

CPU2026 differs from CPU2017 in content, size, and parallelism. It adds domains that CPU2017 does not cover, among them Python interpretation (714.cpython\_r), homomorphic-encryption query processing (750.sealcrypto\_r), spiking-neural-network simulation (767.nest\_r/867.nest\_s), and graph analytics (854.graph500\_s), and its sources follow the C18, C++2017, and Fortran-2018 standards~\cite{specdocs2026}. Rate benchmarks are sized to fit in 2~GB per copy and speed benchmarks in 64~GB, and parallelism can be used in 22 of the 26 speed benchmarks through OpenMP, C++ threads, Fortran \texttt{do concurrent}, or multiple processes~\cite{specdocs2026}. On a common platform, the largest resident set grows from 1.7~GB to 2.2~GB and the instruction count grows by 1.61$\times$ for INT rate and 23.21$\times$ for INT speed benchmarks~\cite{li2026spec}. During development, SPEC adapted the applications to keep execution in user code, for example by buffering output in memory and reducing file input and output~\cite{spec2026next,alotoom2026fidelity}.

\begin{table}[!t]
\centering
\caption{Platform and software configuration.}
\label{tab:platform}
\footnotesize
\begin{tabularx}{\columnwidth}{@{}>{\raggedright\arraybackslash}p{0.17\columnwidth}>{\raggedright\arraybackslash}X@{}}
\toprule
Component & Configuration \\
\midrule
Processor & Intel Xeon Platinum 8160 (Skylake-SP), 2 sockets $\times$ 24 cores \\
Compiler & GCC 13.2.0, identical optimization flags and \texttt{-march} for both suites \\
OS & Rocky Linux, one kernel for all runs \\
Profiler & Linux \texttt{perf}, \texttt{perf\_event\_paranoid}=0, no root, NMI watchdog on, 3 generic + 3 fixed counters \\
\bottomrule
\end{tabularx}
\end{table}

\subsection{Workload Characterization and Benchmark Similarity}
\label{sec:bg-similarity}

Workload characterization describes each benchmark by a vector of metrics and compares benchmarks in the resulting workload space~\cite{eeckhout2002workload,phansalkar2005similarity}. The metrics are either microarchitecture-dependent, such as IPC and cache miss rates measured with hardware counters on a specific processor~\cite{panda2018wait,limaye2018spec,navarro2019memory}, or microarchitecture-independent, such as instruction mix, working-set size, and branch predictability measured with binary instrumentation~\cite{joshi2006similarity,hassan2020archindep}. Because many metrics are correlated, they are standardized and reduced with principal component analysis (PCA), which yields uncorrelated principal components (PCs) ordered by explained variance~\cite{jolliffe2016pca}. Benchmarks are then clustered in the PC space, and the distance between benchmarks measures their similarity, the redundancy within the suite, and how much of the workload space the suite covers~\cite{phansalkar2005similarity,phansalkar2007}.

Clustering also supports subsetting, in which one representative per cluster, typically the benchmark closest to the cluster center, stands in for the cluster in simulation and design studies~\cite{eeckhout2002workload,phansalkar2007}. A subset is evaluated by how closely it reproduces a suite-level quantity, such as the suite score or the mean of a metric, and is compared with randomly selected subsets of the same size to show that the selection improves on chance~\cite{vandierendonck2004subsetting,yi2006subsetting}. A subset is representative only for the metrics on which it is selected or validated. A subset selected on architecture metrics therefore represents OS behavior only to the extent that the two are related.

\section{Experimental Methodology}
\label{sec:method}

\begin{table}[!t]
\centering
\caption{Counter groups. Every group also records \texttt{instructions}, \texttt{cpu-cycles}, and \texttt{ref-cycles}.}
\label{tab:counters}
\footnotesize
\begin{tabularx}{\columnwidth}{@{}>{\raggedright\arraybackslash}p{0.09\columnwidth}>{\raggedright\arraybackslash}X@{}}
\toprule
Group & Events \\
\midrule
g01 & \texttt{mem\_inst\_retired.all\_loads}, \texttt{.all\_stores}, \texttt{L1-dcache-load-misses} \\
g02 & \texttt{br\_inst\_retired.all\_branches}, \texttt{branch-misses}, \texttt{L1-icache-load-misses} \\
g03 & \texttt{br\_inst\_retired.near\_taken}, \texttt{l2\_rqsts.miss}, \texttt{longest\_lat\_cache.miss} \\
g04 & \texttt{\{dtlb\_load,dtlb\_store,itlb\}\_misses} \texttt{.miss\_causes\_a\_walk} \\
g05 & \texttt{dtlb\_load\_misses.walk\_active}, \texttt{.walk\_completed}, \texttt{itlb\_misses.walk\_completed} \\
g06 & \texttt{fp\_arith\_inst\_retired.scalar}, \texttt{.vector}, \texttt{idq\_uops\_not\_delivered.core} \\
g07 & \texttt{cycle\_activity.stalls\_l1d\_miss}, \texttt{.stalls\_l2\_miss}, \texttt{.stalls\_mem\_any} \\
unc & \texttt{unc\_m\_cas\_count.all} (system-wide) \\
g\_os & \texttt{page-faults}, \texttt{minor-faults}, \texttt{major-faults}, \texttt{context-switches}, \texttt{cpu-migrations}, \texttt{cgroup-switches}, \texttt{alignment-faults}, \texttt{emulation-faults} \\
\bottomrule
\end{tabularx}
\end{table}

\subsection{Platform and Build}
\label{sec:method-platform}
\label{sec:method-build}

Tables~\ref{tab:platform} and~\ref{tab:counters} list the platform and the nine counter groups. All runs used the Skylake nodes of a shared production cluster as an unprivileged user (\texttt{perf\_event\_paranoid}=0) and the same Rocky Linux kernel, so differences between the suites do not reflect system software. The processor is one of the nine platforms of a prior CPU2026 characterization~\cite{li2026spec}, so the architecture-level results also provide an independent check of its measurements. Runs were submitted as SLURM job arrays with one task per benchmark and counter group. Both suites were compiled with GCC 13.2.0 using the same optimization flags and \texttt{-march} setting. 521.wrf\_r, 621.wrf\_s, 527.cam4\_r, 627.cam4\_s, and 628.pop2\_s need \texttt{-fallow-argument-mismatch}, 510.parest\_r needs \texttt{-fno-new-ttp-matching}, and 526.blender\_r needs source patches. Rate benchmarks ran as a single copy. Speed benchmarks ran on one core in every core group, as cycles divided by elapsed time and core frequency is 0.9 to 1.0 for all 26 CPU2026 speed benchmarks and never above 1.0 for the valid CPU2017 ones, where values below 1.0 reflect time off the CPU. The results therefore describe single-threaded speed runs.

\subsection{Counter Budget and OS Events}
\label{sec:bg-counters}

Each Skylake core has three fixed counters (instructions, cycles, and reference cycles) and programmable counters, of which the non-maskable interrupt (NMI) watchdog occupies one that unprivileged users cannot release, leaving three. To avoid the error of time multiplexing~\cite{mytkowicz2007interpolation}, each run collects one group of at most three programmable events, so the runs of a benchmark must execute the same work. Linux exposes eight software events to unprivileged users~\cite{perfeventopen2026}, namely page faults and their minor and major components, which are resolved in memory and from storage, respectively~\cite{tirumalasetty2021,haddadi2026pagefault}, context switches, CPU migrations, cgroup switches, and alignment and emulation faults. Kernel time, system calls, and input and output volume require tracing or privileged access and are not measured.
\label{sec:bg-os}

\subsection{Counter Collection and Metrics}
\label{sec:method-counters}
\label{sec:method-metrics}

\begin{table}[!t]
\centering
\caption{Metrics.}
\label{tab:metrics}
\footnotesize
\begin{tabularx}{\columnwidth}{@{}>{\raggedright\arraybackslash}p{0.3\columnwidth}>{\raggedright\arraybackslash}X@{}}
\toprule
Metric & Definition \\
\midrule
IPC & instructions / cycles (g01) \\
L1I, L1D, L2, LLC MPKI & misses per 1,000 instructions of the same group \\
Branch MPKI & \texttt{branch-misses} per 1,000 instructions (g02) \\
dTLB, iTLB walks & page walks (load + store for dTLB) per M instructions (g04) \\
Vector FP share & vector / (scalar + vector) FP instructions (g06) \\
Memory-stall share & \texttt{stalls\_mem\_any} / cycles (g07) \\
DRAM bytes / instr. & 64 $\times$ \texttt{unc\_m\_cas\_count.all} / g01 instructions \\
Page faults / M instr. & \texttt{page-faults} / g01 instructions $\times 10^6$ \\
OS event rate & event count / elapsed time of the g\_os run \\
\bottomrule
\end{tabularx}
\end{table}

Every benchmark thus has nine complete executions, one per counter group (Table~\ref{tab:counters}). Groups g01 to g07 count three general-purpose core events each, plus the fixed counters. Group unc counts memory-controller column address strobe (CAS) commands, which the uncore counts system-wide, and g\_os counts the eight OS events of Section~\ref{sec:bg-os}. The instruction count of each group run is thus an independent check that the runs of a benchmark executed the same work, and runs are accepted when the instruction counts of the seven core groups agree within 2\% and their cycle counts within 5.5\%. Under this check, the CPU2026 speed benchmarks 800.pot3d\_s, 817.flac\_s, 821.gcc\_s, 823.llvm\_s, 827.cppcheck\_s, 838.diamond\_s, 846.minizinc\_s, 872.marian\_s, and 881.neutron\_s contribute architecture metrics only because their uncore and OS groups ran with more threads than their core groups, and the TLB metrics of 867.nest\_s are excluded. The metrics are instructions per cycle (IPC), misses per kilo-instruction (MPKI) for the level-1 instruction and data caches (L1I, L1D), the level-2 cache (L2), and the last-level cache (LLC), branch MPKI, and data and instruction TLB (dTLB, iTLB) walks per million instructions, as defined in Table~\ref{tab:metrics}. Each comes from a single group run, so numerator and denominator come from the same execution. DRAM traffic and page faults have no instruction count in their own group and are divided by that of g01. OS events are reported per million instructions and per second of the g\_os run. Raw counts are not compared across rate and speed benchmarks, because speed runs are about eight times longer.

\subsection{Statistics}
\label{sec:method-stats}

Suite comparisons use medians, rate with rate and speed with speed. Associations are measured with Spearman rank correlation $\rho$, which does not assume linearity and is insensitive to the heavy tails of per-instruction metrics. For similarity analysis, each benchmark is described by the eleven architecture metrics of Table~\ref{tab:metrics}, each transformed with $\log(1+x)$ and standardized. Ward hierarchical clustering partitions a suite into $k$ clusters, and the benchmark closest to each centroid represents its cluster, weighted by cluster size~\cite{eeckhout2002workload,phansalkar2007}. The error of a subset on a metric is the relative difference between the weighted subset mean and the suite mean, and the architecture error averages it over the ten metrics other than the vector FP share, which is near zero for most benchmarks. Each subset is compared with 2,000 random subsets of the same size~\cite{vandierendonck2004subsetting,yi2006subsetting}. Subsets are also selected with the procedure of prior CPU2026 work~\cite{li2026spec}, which applies PCA to the same eleven metrics, hierarchical clustering on the PCs that explain at least 80\% of the variance, and the medoid of each cluster as its representative~\cite{li2026spec,jolliffe2016pca}.
\section{Architecture-Level Characterization}
\label{sec:arch}

\begin{figure}[!t]
\centering
\includegraphics[width=\columnwidth]{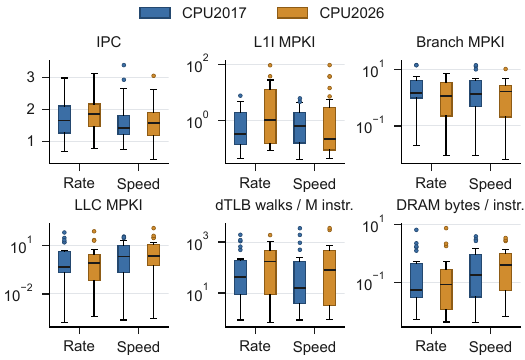}
\caption{Architecture metrics of CPU2017 and CPU2026, rate and speed benchmarks (log scale except IPC).}
\label{fig:arch}
\end{figure}

This section compares the two suites on the eleven architecture metrics of Table~\ref{tab:metrics}. Medians are compared rate with rate and speed with speed, because the two types differ in run length and, for most programs, in input. Speed benchmarks run single-threaded (Section~\ref{sec:method-build}), so their metrics describe one thread rather than the parallel run. All 95 benchmarks contribute architecture metrics, except the TLB metrics of 867.nest\_s, and the nine CPU2026 speed benchmarks without uncore data are excluded from the DRAM comparisons (Section~\ref{sec:method-counters}). Correlations are Spearman rank correlations across the benchmarks of one suite, and where two values are given, the first is for CPU2017 and the second for CPU2026. Section~\ref{sec:arch-ipc} covers IPC, the front end, and branches, Section~\ref{sec:arch-cache} the caches and memory traffic, and Section~\ref{sec:arch-tlb} address translation and vector use.

\subsection{IPC, Front End, and Branch Behavior}
\label{sec:arch-ipc}

Figure~\ref{fig:arch} shows the distributions of IPC, L1I MPKI, branch MPKI, LLC MPKI, dTLB walks, and DRAM traffic for both suites. Front-end pressure increases in CPU2026, but only in a small group of benchmarks with large code. Thirteen CPU2026 benchmarks have more than 10 L1I MPKI, while no CPU2017 benchmark does. The highest are 709.cactus\_r and 809.cactus\_s (91 and 92), 753.ns3\_r, 853.ns3\_s, and 835.gem5\_s (36 to 37), and 723.llvm\_r (27), whereas the highest CPU2017 value is 7.7 (502.gcc\_r). Most other benchmarks change little. The median L1I MPKI of INT rate benchmarks increases from 1.48 to 1.81, and the rate median rises from 0.34 to 1.03 mainly because CPU2026 rate has more INT benchmarks (14 against 10). L1I MPKI and the iTLB walk rate are strongly correlated ($\rho = 0.70$ for CPU2017 and 0.78 for CPU2026), so these benchmarks miss in both the instruction cache and the instruction TLB. CPU2026 thus gives front-end studies, such as instruction prefetching or larger instruction caches, test cases that CPU2017 lacks. Such studies should report these benchmarks individually, because the suite median does not show them.

CPU2026 exhibits lower branch MPKI, and IPC still depends mostly on memory behavior. Branch MPKI falls in every sub-suite, from 4.15 to 2.96 (INT rate), 4.21 to 2.57 (INT speed), 1.07 to 0.25 (FP rate), and 0.45 to 0.16 (FP speed), as prior work also reports for INT rate~\cite{li2026spec}. The speed median still rises, from 1.37 to 1.66, because INT benchmarks have about ten times the branch MPKI of FP benchmarks and the median of the whole suite depends on how many of each it contains. Suites should therefore be compared separately for INT and FP benchmarks. The median IPC rises from 1.65 to 1.87 for rate and from 1.42 to 1.57 for speed benchmarks. IPC is strongly correlated with the memory-stall share ($\rho = -0.79$ and $-0.83$) and with LLC MPKI ($-0.66$ and $-0.53$), but not with L1I MPKI (0.05 and $-0.23$) or branch MPKI ($-0.07$ and $-0.16$). On this processor, memory behavior explains most of the IPC differences between benchmarks, so front-end and branch predictor improvements are likely to raise suite scores less than memory-system improvements.

\subsection{Caches, Memory Stalls, and DRAM Traffic}
\label{sec:arch-cache}

\begin{figure}[!t]
\centering
\includegraphics[width=\columnwidth]{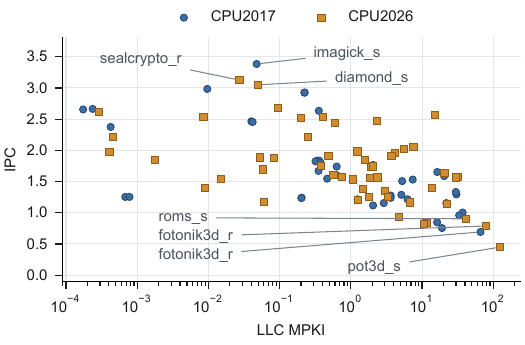}
\caption{IPC vs.\ LLC MPKI for every benchmark of both suites.}
\label{fig:ipc-llc}
\end{figure}

CPU2026 benchmarks miss less in the private caches and more in the LLC. For rate benchmarks, the median L1D MPKI falls from 26.7 to 15.0 and L2 MPKI from 10.5 to 4.3, while LLC MPKI rises from 0.47 to 0.86. Speed benchmarks show the same pattern (L1D 30.2 to 22.4, L2 11.3 to 7.6, LLC 2.08 to 2.22). The median memory-stall share rises from 15.3\% to 16.3\% for rate and from 16.2\% to 22.8\% for speed benchmarks, and DRAM traffic rises from 0.054 to 0.084 and from 0.18 to 0.40 bytes per instruction. CPU2026 benchmarks reuse recent data well, but more of their data does not fit in the LLC. LLC MPKI is correlated with the resident set size of the rate benchmarks ($\rho = 0.68$ and 0.70), and the largest resident set grows from 1.7~GB to 2.2~GB~\cite{li2026spec}. Figure~\ref{fig:ipc-llc} plots IPC against LLC MPKI for every benchmark. IPC falls as LLC MPKI rises, from below 1 LLC MPKI for the high-IPC benchmarks to 123 for 800.pot3d\_s. Each LLC miss causes a median of 105 bytes of DRAM traffic for CPU2017 and 95 bytes for CPU2026, more than the 64-byte cache line. Prefetches and writebacks thus add about 50\% more traffic than the misses alone, and other jobs on the node add a small amount. CPU2026 is therefore more useful than CPU2017 for LLC and memory studies and less useful for private-cache studies. Memory bandwidth studies should use measured DRAM traffic, because LLC MPKI underestimates it.

\subsection{Address Translation and Vector Usage}
\label{sec:arch-tlb}

The data TLB shows the largest change between the suites, and this change is not related to cache behavior. The median dTLB walk rate rises from 43 to 175 per million instructions for rate and from 16 to 78 for speed benchmarks, increases of 4.1$\times$ and 4.9$\times$. The highest rates are 3,529 for 853.ns3\_s, 3,502 for 620.omnetpp\_s, and 2,981 for 829.abc\_s. The walk rate is not correlated with LLC MPKI ($\rho = 0.14$ for CPU2017 and 0.00 for CPU2026), and for CPU2026 rate benchmarks not with resident set size either ($\rho = -0.16$). A benchmark can therefore have many TLB misses with few cache misses or a small memory footprint, because TLB misses depend on how accesses are spread across pages, not on the total amount of memory. Studies of huge pages, larger TLBs, or faster page walks are more relevant for CPU2026 than for CPU2017, and they should choose benchmarks by measured walk rate rather than by cache misses or footprint. Most FP benchmarks use few vector instructions, with median vector shares of FP instructions below 3\% in every group. Only 549.fotonik3d\_r, 749.fotonik3d\_r, 554.roms\_r, 654.roms\_s, 765.roms\_r, 865.roms\_s, 628.pop2\_s, 766.femflow\_r, and 800.pot3d\_s use vector instructions for more than 65\% of their FP work, so wider vector units would help only these few benchmarks.
\section{OS-Level Characterization}
\label{sec:os}

\begin{figure}[!t]
\centering
\includegraphics[width=\columnwidth]{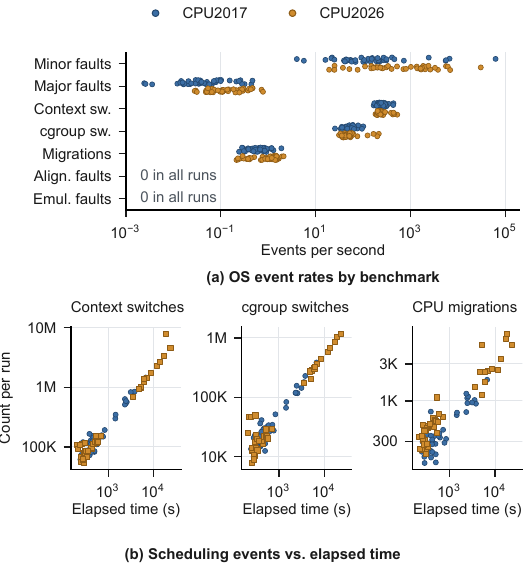}
\caption{OS events. (a) Per-second rate of each Linux perf software event for every benchmark (log scale). (b) Context-switch, cgroup-switch, and CPU-migration counts against elapsed time.}
\label{fig:os-inventory}
\end{figure}

\subsection{Event Inventory}
\label{sec:os-inventory}

Figure~\ref{fig:os-inventory} shows the per-second rate of each OS event for every benchmark with valid OS data (a) and the scheduling-event counts against elapsed time (b). Of the eight OS events, only page faults vary substantially across benchmarks. Minor faults make up 99.9\% of all page faults. Their rate per instruction varies by a factor of about 45,000 across CPU2017 benchmarks and 5,000 across CPU2026 benchmarks, and the median rates are 128 and 397 per second. Major faults are rare, tens to hundreds per run, and come from reading the program binary, shared libraries, and input files. Context switches, cgroup switches, and migrations occur at similar rates in every benchmark, with medians of about 230, 51, and 1 per second, and alignment and emulation faults never occur. For SPEC CPU, page faults are therefore the only OS event that describes the workload, and the other events are mainly useful for checking the measurement environment.

\subsection{Scheduling Events}
\label{sec:os-scheduling}

Scheduling events depend on the node rather than on the benchmark. The number of context switches grows with run time ($\rho = 0.87$ for CPU2017 and 0.86 for CPU2026), and the context-switch rate varies little across benchmarks. Its coefficient of variation is 0.23 and 0.32, against 4.7 and 2.5 for the page-fault rate. The rate is not correlated with page faults or with any architecture metric ($|\rho| \le 0.38$ and $\le 0.46$). Each benchmark is a single process that rarely waits, so most context switches come from other activity on the node~\cite{tsafrir2007interrupts}. Even the highest rate, 523 per second for 714.cpython\_r, is less than 2.3 times the median. This matches the CPU2026 goal of keeping execution in user code~\cite{spec2026next}, and CPU2017 behaves the same way. Migrations are more frequent in rate than in speed runs (medians of 0.69 and 0.45 per second for CPU2017 and 1.22 and 0.40 for CPU2026), which is consistent with migrations happening mostly when a process starts. Single-copy SPEC CPU runs therefore do not test the scheduler, and differences in these counts between systems reflect system noise rather than the workload.

\subsection{Memory-Management Events}
\label{sec:os-memory}

\begin{figure}[!t]
\centering
\includegraphics[width=\columnwidth]{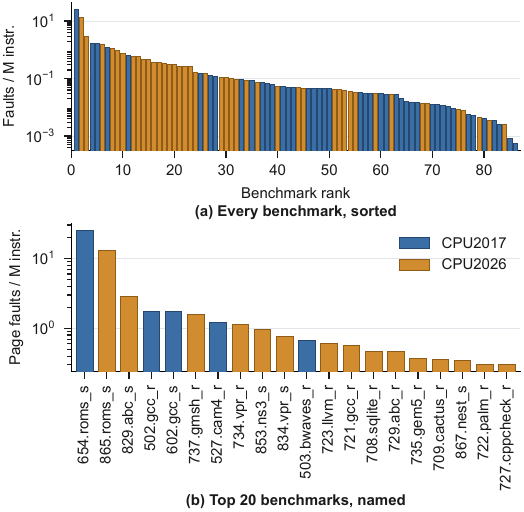}
\caption{Page faults per million instructions (log scale). (a) Every benchmark, sorted. (b) The 20 benchmarks with the highest rates.}
\label{fig:faults}
\end{figure}

Figure~\ref{fig:faults}(a) sorts all benchmarks by page faults per million instructions, and Fig.~\ref{fig:faults}(b) names the 20 highest. Page faults come mostly from a few benchmarks. The median is 0.045 for CPU2017 and 0.21 for CPU2026 rate benchmarks, about five times higher in CPU2026, but only four benchmarks in each suite have more than one. 654.roms\_s (25) and 865.roms\_s (13) have the most. They are followed, at 0.98 to 2.9, by compilers, logic synthesis and placement tools, a mesh generator, a climate model, and a network simulator from both suites (829.abc\_s, 502.gcc\_r, 602.gcc\_s, 737.gmsh\_r, 527.cam4\_r, 734.vpr\_r, and 853.ns3\_s). 654.roms\_s alone accounts for 78\% of the sum of page faults per million instructions over all CPU2017 benchmarks, and the top five benchmarks for 95\%. In CPU2026, 865.roms\_s accounts for 50\% and the top five for 75\%. As a result, the suite mean is 23 times the median in CPU2017 and 6 times the median in CPU2026.

Page faults also depend more on the input than architecture metrics do. Programs with both a rate and a speed version number 19 in CPU2017 and 10 in CPU2026, and all but six CPU2017 programs use a different input in each version. The two versions differ in page faults per instruction by a median factor of 2.2 in CPU2017 and 6.3 in CPU2026, but by at most 1.5 in IPC, L1I MPKI, L1D MPKI, and branch MPKI, and by 2.0 and 4.0 in dTLB walks. The largest differences are 470$\times$ between 554.roms\_r and 654.roms\_s and 150$\times$ between 765.roms\_r and 865.roms\_s. Architecture metrics mostly reflect the main loops of a program, which change little with the input. Page faults instead depend on how much memory the program allocates and frees for a given input. Memory-management studies thus have only a few fault-intensive SPEC CPU benchmarks to choose from, and an average over the suite mostly reflects one benchmark. The rate and speed versions of a program also cannot replace each other in such studies.

\subsection{Page Faults and Resident Set Size}
\label{sec:os-drivers}

\begin{figure}[!t]
\centering
\includegraphics[width=\columnwidth]{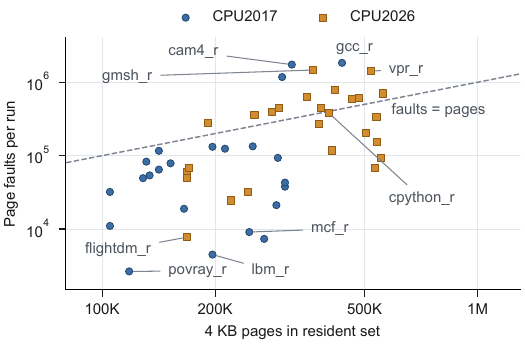}
\caption{Page faults per run vs.\ 4 KB pages in the resident set for rate benchmarks. The dashed line marks faults equal to pages.}
\label{fig:faults-rss}
\end{figure}

Figure~\ref{fig:faults-rss} compares the number of page faults of each rate benchmark with the number of 4~KB pages in its resident set. Because the first access to each page causes one minor fault, the ratio shows how a program uses memory, and page faults depend on how a program allocates memory more than on how much memory it uses. The resident set sizes come from prior work~\cite{li2026spec} on another platform, so the ratios are estimates. Benchmarks above the line fault on the same pages repeatedly because they free and reallocate memory, for example, 527.cam4\_r (5.4 faults per resident page), 502.gcc\_r (4.2), and 737.gmsh\_r (4.0). Benchmarks near the line touch each page about once, for example, 714.cpython\_r (0.95). Benchmarks far below the line, such as 511.povray\_r and 519.lbm\_r (0.02) and 505.mcf\_r (0.04), are consistent with huge pages or with memory that is allocated but never touched. The Spearman correlations between page faults and resident set size are $\rho = 0.40$ for CPU2017 and 0.44 for CPU2026. In CPU2026, 15 of 26 rate benchmarks are near or above the line, against 9 of 23 in CPU2017 (median ratios 0.83 and 0.38), which explains why the typical CPU2026 benchmark has more page faults. The time spent handling faults was not measured. With a reported average cost of 4,900 cycles per minor fault, about 1.8~$\mu$s at 2.78~GHz~\cite{valinor2026}, faults take an estimated 11\% of the run time of 654.roms\_s, 5\% of 865.roms\_s, about 1\% of six other benchmarks, and less for the rest. Techniques that make each fault cheaper should therefore be tested on benchmarks that reallocate memory, such as 527.cam4\_r and 502.gcc\_r, while huge-page studies need benchmarks with large footprints, which form a different set. Except for 654.roms\_s and 865.roms\_s, page faults have little effect on run time, so they matter for memory-management studies but not for SPEC scores.
\section{Cross-Layer Analysis}
\label{sec:crosslayer}

\begin{figure}[!t]
\centering
\includegraphics[width=\columnwidth]{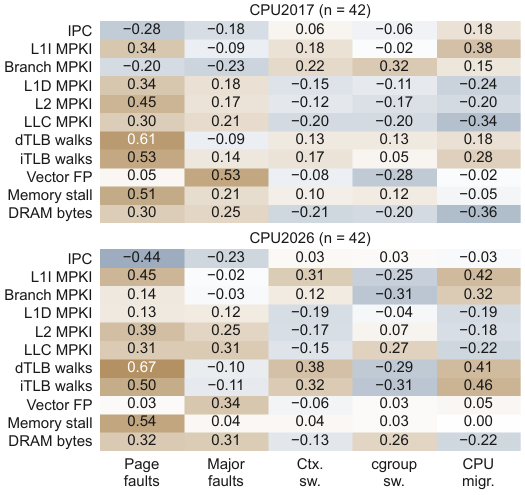}
\caption{Spearman rank correlation of each OS metric with each architecture metric, per suite. Page faults are per million instructions, and the other OS metrics are per second. Blue is negative and brown is positive.}
\label{fig:corr}
\end{figure}

\subsection{Predicting OS Behavior From Architecture Metrics}
\label{sec:xl-predict}

Architecture metrics cannot predict page faults well. This section tests the relation in each suite separately, using the 42 CPU2017 and 42 CPU2026 benchmarks with valid architecture and OS data. Figure~\ref{fig:corr} shows the rank correlation of each OS metric with each architecture metric. Among the eleven individual architecture metrics, the dTLB walk rate exhibits the highest absolute Spearman correlation with page faults per million instructions ($\rho = 0.61$ for CPU2017 and 0.67 for CPU2026). Scheduling rates are not correlated with any metric ($|\rho| \le 0.46$) because they hardly differ between benchmarks (Section~\ref{sec:os-scheduling}), so the rest of this section considers only page faults.

Combining the metrics provides limited improvement in predictive accuracy. A ridge regression that predicts log page faults per instruction from all eleven architecture metrics, tested with leave-one-out cross-validation, explains at most 28\% of the variance for CPU2017 and 36\% for CPU2026. This is about the same as the dTLB walk rate alone (22\% and 36\%). The typical prediction is off by a factor of 2.6 for both suites, while predicting the suite median for every benchmark is off by 2.9 and 3.3. The dTLB walk rate is partly correlated with page faults because both increase when a program frees and reallocates memory. Faults per resident page are correlated with the dTLB walk rate ($\rho = 0.39$ and 0.58), but the walk rate is correlated with resident set size only in CPU2017 (0.41 and $-0.16$). Reallocated memory needs new page mappings, which cause TLB misses, but most TLB misses come from other access patterns.

\begin{figure}[!t]
\centering
\includegraphics[width=\columnwidth]{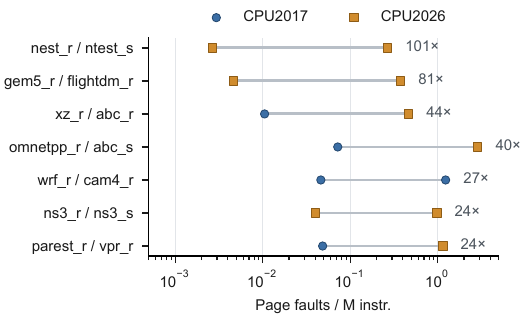}
\caption{Architecturally nearest benchmark pairs that differ most in page faults per million instructions.}
\label{fig:pairs}
\end{figure}

Figure~\ref{fig:pairs} lists the pairs of nearest neighbors in the architecture metrics that differ most in page faults. Benchmarks with nearly the same architecture metrics can differ by up to 101$\times$ in page faults, as 767.nest\_r and 807.ntest\_s do, and the pairs differ by 40$\times$ even across suites, as 520.omnetpp\_r and 829.abc\_s do. 853.ns3\_s and 753.ns3\_r are the same program with different inputs, and they have nearly the same architecture metrics but differ by 24$\times$ in page faults. Existing architecture-level characterizations, including those of CPU2026, therefore cannot show which benchmarks stress memory management. OS events must be measured directly, which takes one more unprivileged run per benchmark.

\subsection{Principal Components and Page Faults}
\label{sec:xl-pca}

\begin{figure}[!t]
\centering
\includegraphics[width=\columnwidth]{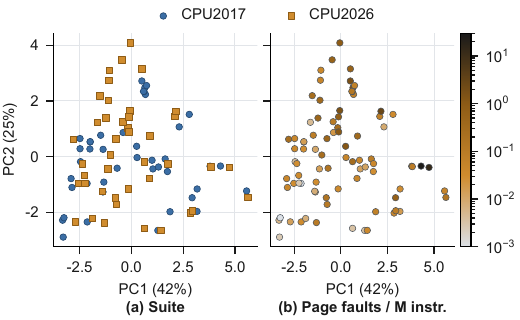}
\caption{First two PCs of the 11 architecture metrics, (a) by suite and (b) colored by page faults per million instructions.}
\label{fig:pca}
\end{figure}

Principal component analysis (PCA) combines the eleven standardized architecture metrics into a few uncorrelated principal components (PCs), each a weighted sum of the metrics (Section~\ref{sec:bg-similarity}). Subsetting methods group benchmarks by their first few PCs, so two benchmarks that are close in these PCs are treated as similar. Three PCs explain 80.9\% of the variance for CPU2017, and four explain 86.6\% for CPU2026. In both suites, PC1 is mostly L2 MPKI, LLC MPKI, and DRAM bytes per instruction, so it measures memory intensity. PC2 is mostly dTLB walks, together with iTLB walks and L1I MPKI for CPU2017 or with iTLB walks and the memory-stall share for CPU2026. Figure~\ref{fig:pca} plots the benchmarks of both suites on the first two PCs of a joint PCA, which explain 42\% and 25\% of the variance. Benchmarks with many page faults are spread across this plane, and the absolute Spearman correlations between page-fault intensity and each principal component used for subsetting are at most 0.44 for CPU2017 and 0.63 for CPU2026. Benchmarks that PCA-based subsetting treats as similar can therefore differ greatly in page faults, so a subset chosen this way represents the architecture metrics but not page faults.

\subsection{Subset Representativeness}
\label{sec:xl-subsets}
\label{sec:xl-control}

\begin{figure}[!t]
\centering
\includegraphics[width=\columnwidth]{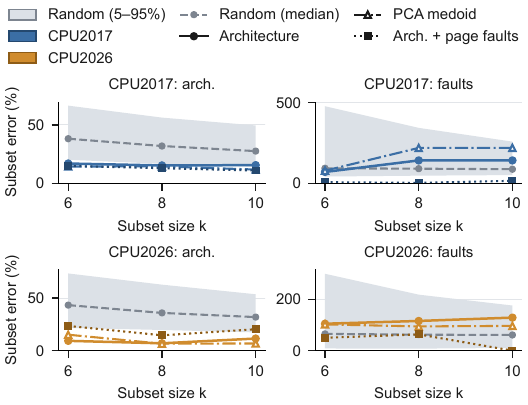}
\caption{Subset error against subset size for each selection method and for 2,000 random subsets (median and 5th--95th percentile band).}
\vspace{-2mm}
\label{fig:subsets}
\end{figure}

Figure~\ref{fig:subsets} shows the error of subsets of 6, 8, and 10 benchmarks relative to the suite mean, compared with the median and 5th--95th percentile range of 2,000 random subsets. For architecture metrics, subsets chosen by Ward clustering have errors of 15\% to 17\% for CPU2017 and 7\% to 12\% for CPU2026, while random subsets have median errors of 28\% to 38\% and 32\% to 43\%. For page faults, the same subsets have errors of 70\% to 142\% for CPU2017 and 106\% to 129\% for CPU2026. Random subsets have median errors of 87\% to 93\% and 62\% to 66\%, and only 18\% to 69\% and 15\% to 21\% of them do worse. The clustered subsets are thus no better than random subsets for CPU2017 and worse than most of them for CPU2026. Subsets chosen with the PCA method of prior work give the same result. Their architecture errors, 12\% to 14\% for CPU2017 and 7\% to 15\% for CPU2026, are lower than those of 98\% to 100\% of random subsets, but their page-fault errors, 78\% to 220\% and 95\% to 103\%, are lower than those of only 18\% to 67\% and 15\% to 22\%.

The page-fault error depends mainly on one benchmark in each suite. In CPU2017, the 6-benchmark subset leaves out 654.roms\_s, which accounts for 78\% of the total, and underestimates the suite mean by 70\%. The 8- and 10-benchmark subsets include it with the weight of its whole cluster and overestimate the mean by 142\%. In CPU2026, every subset includes 865.roms\_s with a weight larger than its share of the suite, and every one overestimates the mean by about 100\%. A subset represents page faults only if it includes 654.roms\_s or 865.roms\_s with the right weight, and architecture metrics do not ensure this. Adding page faults as a clustering feature lowers the CPU2017 page-fault error to 2\% to 15\% with similar architecture error, but it does not consistently help for CPU2026 (1\% to 64\%).

Errors use arithmetic means because the target is the suite mean of a per-instruction rate. With geometric means, the page-fault error of the 6-benchmark CPU2017 subset rises from 70\% to 104\%, so the size of the error depends on which mean is used. Adding page faults as a twelfth feature changes the clusters about as much as adding a feature with random values. The adjusted Rand index between the clusters with and without page faults is 0.92 for CPU2017 and 0.65 for CPU2026, and it is 0.88 and 0.72 when the page-fault values are randomly shuffled. A change in the clusters after adding a feature therefore does not show that the feature carries information, so the conclusions here rely on the correlations and on comparisons with random subsets. A subset should be checked on every metric a study uses, against random subsets of the same size, and not only on the suite score. For metrics such as page faults, where a few benchmarks dominate, a subset for memory-management studies should include those benchmarks or report them separately.
\section{CPU2017 Versus CPU2026}
\label{sec:compare}

\begin{figure}[!t]
\centering
\includegraphics[width=\columnwidth]{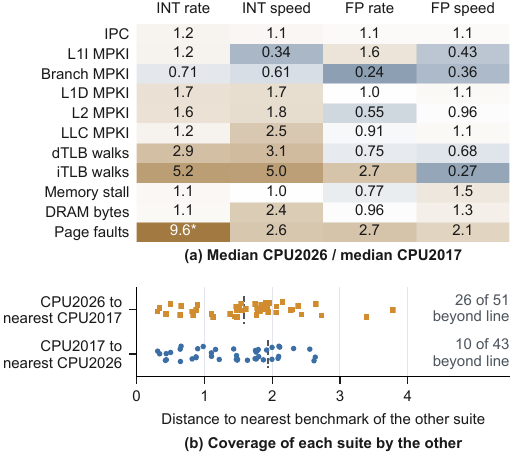}
\caption{CPU2026 against CPU2017. (a) Ratio of sub-suite medians (* significant at 5\%). (b) Distance to the nearest benchmark of the other suite.}
\vspace{-2mm}
\label{fig:compare}
\end{figure}

\subsection{Differences Within Each Sub-Suite}
\label{sec:compare-subsuite}

Figure~\ref{fig:compare}(a) compares the two suites within each sub-suite, which removes the effect of their different INT and FP mix. Almost all of the change is in the INT benchmarks. In INT rate and INT speed, the median L1D and L2 MPKI rise by 1.6$\times$ to 1.8$\times$, the dTLB walk rate by 2.9$\times$ to 3.1$\times$, and the iTLB walk rate by 5.0$\times$ to 5.2$\times$. In FP rate and FP speed, most memory metrics change by less than 1.5$\times$, and the dTLB walk rate falls. Branch MPKI falls in all four sub-suites, and the median IPC rises by at most 19\%. The INT benchmarks of CPU2026 thus have much larger data and code working sets than those of CPU2017, whereas the FP benchmarks behave much like their CPU2017 counterparts except for easier branches.

The suite medians of Section~\ref{sec:arch} partly reflect this mix rather than a change in the benchmarks. CPU2026 rate has 14 INT benchmarks of 26, against 10 of 23 CPU2017 rate benchmarks, and INT benchmarks have far fewer L1D misses than FP benchmarks. The median L1D MPKI of rate benchmarks therefore falls from 26.7 to 15.0, even though it rises by 1.7$\times$ in INT rate and does not change in FP rate. A comparison of whole suites can thus point in the opposite direction from every sub-suite, so comparisons between SPEC CPU suites should be made per sub-suite.

Several median differences are substantial but rarely statistically significant. With 10 to 14 benchmarks per sub-suite, a Mann--Whitney test finds a difference at the 5\% level only for page faults in INT rate, where the median rises by 9.6$\times$. The other changes agree in direction across related metrics, such as L2 MPKI, LLC MPKI, and DRAM traffic in INT speed, but benchmarks within a sub-suite vary too much for any single median to be a firm result. Claims that one suite is more memory-bound than the other should therefore rest on the full distributions or on individual benchmarks rather than on medians alone.

The suites also differ in run length, which affects simulation cost. The median rate benchmark executes about the same number of instructions in both suites (1.67 and 1.56 trillion). The median speed benchmark with OS data executes 4.4$\times$ more in CPU2026 (4.6 and 20.2 trillion), and its single-threaded run takes a median of 6,006 seconds against 1,442 seconds. For FP speed, the increase of 3.9$\times$ is significant at the 5\% level. Profiling a CPU2026 speed benchmark or selecting its simulation points therefore takes about four times longer than for CPU2017.

\subsection{Coverage and Redundancy}
\label{sec:compare-coverage}

Figure~\ref{fig:compare}(b) shows how well each suite covers the other. For every benchmark, it plots the distance to the nearest benchmark of the other suite in the space of the nine architecture metrics that all benchmarks have. A point beyond the dashed line is farther from the other suite than 90\% of that suite's benchmarks are from their own nearest neighbor, so it has no close counterpart. Half of CPU2026, 26 of 51 benchmarks, lies beyond the line. These include 709.cactus\_r and 809.cactus\_s, 735.gem5\_r and 835.gem5\_s, 748.flightdm\_r, 829.abc\_s, 753.ns3\_r and 853.ns3\_s, and 767.nest\_r, which are the large-code and translation-intensive benchmarks of Section~\ref{sec:arch}. CPU2026 therefore adds new behavior, not only new programs with familiar behavior. Retaining a benchmark name does not necessarily imply similar architectural behavior. 710.omnetpp\_r has 11 times the L1I MPKI of 520.omnetpp\_r, one-fortieth of its LLC MPKI, and 1.7 times its IPC.

Coverage in the other direction is also incomplete. Ten of 43 CPU2017 benchmarks have no close CPU2026 counterpart. Among them are 505.mcf\_r and 605.mcf\_s, which combine high branch MPKI, frequent cache misses, and low IPC, and 548.exchange2\_r and 648.exchange2\_s, which have very few cache misses and high IPC. 523.xalancbmk\_r, 623.xalancbmk\_s, 521.wrf\_r, and 628.pop2\_s also lie beyond the line. Replacing CPU2017 with CPU2026 thus removes some behaviors as well as adding new ones, and studies that depend on these behaviors may need to keep the CPU2017 benchmarks.

CPU2026 is also less redundant. The median distance from a benchmark to its nearest neighbor in the same suite is 0.76 for CPU2017 and 1.46 for CPU2026. The difference comes from the rate and speed versions of the same program. In CPU2017, the two versions are nearest neighbors for 31 of 38 benchmarks, with a median distance of 0.76, whereas in CPU2026 they are nearest neighbors for 16 of 26, with a median distance of 1.23. Without these pairs, the nearest-neighbor distances of the two suites are the same (1.59 and 1.59), and the total variance of the two suites in this space is similar (8.8 and 9.0). The larger CPU2026 speed inputs thus change behavior, not only run length, so the rate and speed versions of a CPU2026 program are less interchangeable than in CPU2017, and a representative subset of CPU2026 is likely to need more benchmarks.

At the OS level, the suites differ in degree rather than in kind. The median page faults per instruction rise in every sub-suite, by 2.1$\times$ to 9.6$\times$, and the faults are less concentrated in CPU2026. The Gini coefficient of page faults per instruction is 0.93 for CPU2017 and 0.80 for CPU2026, and the most fault-intensive benchmark accounts for 78\% and 50\% of the total. Scheduling events behave the same way in both suites (Section~\ref{sec:os-scheduling}). CPU2026 therefore offers more benchmarks with moderate fault intensity for memory-management studies, although its most fault-intensive benchmark, 865.roms\_s, still dominates any suite average.

\vspace{-2mm}
\section{Related Work}
\label{sec:related}

Workload characterization of SPEC CPU has accompanied every suite generation~\cite{henning2000cpu2000,phansalkar2005similarity,gove2007cpu2006,joshi2006similarity,hebbar2019spec2017,singh2019memory,hassan2020archindep}. For CPU2026, the SPEC suite paper describes the selection and adaptation of the benchmarks~\cite{spec2026next}, another study characterizes the suite on nine platforms with PCA-based subsets and case studies of page sizes, allocators, prefetching, and compilers~\cite{li2026spec}, and further studies cover an AMD EPYC 9755 processor~\cite{kashyap2026epyc} and the fidelity of each benchmark to its upstream application~\cite{alotoom2026fidelity}. These studies measure architecture-level behavior. SPEC monitored system calls and input and output during development~\cite{specdocs2026,spec2026next}, but no study reports OS events per benchmark.

OS research uses SPEC CPU benchmarks to evaluate memory-management mechanisms~\cite{korn2007pagesize,mccurdy2008tlb}, such as huge-page management~\cite{kwon2016ingens}, TLB-aware huge-page policies~\cite{panwar2019hawkeye}, and kernel memory-management policy~\cite{mansi2022cbmm}. More recent architectural proposals target physical memory allocation itself~\cite{valinor2026}. Methodology work on hardware counters, including top-down analysis~\cite{yasin2014}, studies of non-determinism and overcounting~\cite{weaver2013}, and surveys of counter pitfalls~\cite{das2019sok}, informs the collection methodology of Section~\ref{sec:method}. Benchmark suites that ship measurement infrastructure, such as the Koala benchmarks for the shell~\cite{koala2025}, motivate the release of the collection and analysis scripts.

\vspace{-2mm}
\section{Conclusion}
\label{sec:conclusion}

We characterized SPEC CPU2026 and CPU2017 at the architecture and OS levels on the same runs, collecting 33 core, uncore, and OS events on a production cluster without root access. Page faults are the only OS event that varies with the workload. They span more than four orders of magnitude per instruction, concentrate in a few benchmarks, and depend on how memory is allocated rather than on footprint. Architecture metrics have limited predictive power for page faults, and subsets selected on them, with clustering or with PCA, represent the suite’s architecture behavior but not its page faults. Within each sub-suite, CPU2026 differs from CPU2017 mainly in its INT benchmarks, which have larger data and code working sets and more TLB misses, and half of its benchmarks have no close CPU2017 counterpart. Studies of memory-management mechanisms should therefore select and validate benchmarks with measured OS events, and comparisons between suites should be made per sub-suite.

\section*{Acknowledgment}

ChatGPT (OpenAI) and Claude (Anthropic) were used to polish the writing and to write the python scripts. The authors are responsible for all code, data, and text.

\bibliographystyle{IEEEtran}
\bibliography{references}

\begin{thebibliography}{10}
\providecommand{\url}[1]{#1}
\csname url@samestyle\endcsname
\providecommand{\newblock}{\relax}
\providecommand{\bibinfo}[2]{#2}
\providecommand{\BIBentrySTDinterwordspacing}{\spaceskip=0pt\relax}
\providecommand{\BIBentryALTinterwordstretchfactor}{4}
\providecommand{\BIBentryALTinterwordspacing}{\spaceskip=\fontdimen2\font plus
\BIBentryALTinterwordstretchfactor\fontdimen3\font minus
  \fontdimen4\font\relax}
\providecommand{\BIBforeignlanguage}[2]{{%
\expandafter\ifx\csname l@#1\endcsname\relax
\typeout{** WARNING: IEEEtran.bst: No hyphenation pattern has been}%
\typeout{** loaded for the language `#1'. Using the pattern for}%
\typeout{** the default language instead.}%
\else
\language=\csname l@#1\endcsname
\fi
#2}}
\providecommand{\BIBdecl}{\relax}
\BIBdecl

\bibitem{citron2003misspeculation}
D.~Citron, ``{MisSPECulation: partial and misleading use of SPEC CPU2000 in
  computer architecture conferences},'' in \emph{30th Annual International
  Symposium on Computer Architecture, 2003. Proceedings.}\hskip 1em plus 0.5em
  minus 0.4em\relax IEEE Comput. Soc, 2003, pp. 52--59.

\bibitem{amaral2018alberta}
J.~N. Amaral, E.~Borin, D.~R. Ashley, C.~Benedicto, E.~Colp, J.~H.~S. Hoffmam,
  M.~Karpoff, E.~Ochoa, M.~Redshaw, and R.~E. Rodrigues, ``{The Alberta
  Workloads for the SPEC CPU 2017 Benchmark Suite},'' in \emph{2018 IEEE
  International Symposium on Performance Analysis of Systems and Software
  (ISPASS)}.\hskip 1em plus 0.5em minus 0.4em\relax IEEE, Apr. 2018, pp.
  159--168.

\bibitem{navarro2019memory}
A.~Navarro-Torres, J.~Alastruey-Benedé, P.~Ibáñez-Marín, and
  V.~Viñals-Yúfera, ``{Memory hierarchy characterization of SPEC CPU2006 and
  SPEC CPU2017 on the Intel Xeon Skylake-SP},'' \emph{PLOS ONE}, vol.~14,
  no.~8, p. e0220135, Aug. 2019.

\bibitem{bucek2018spec2017}
J.~Bucek, K.-D. Lange, and J.~v.~Kistowski, ``{SPEC CPU2017: Next-Generation
  Compute Benchmark},'' in \emph{Companion of the 2018 ACM/SPEC International
  Conference on Performance Engineering}.\hskip 1em plus 0.5em minus
  0.4em\relax ACM, Apr. 2018, pp. 41--42.

\bibitem{spec2026next}
M.~Madhav, A.~Lee, A.~Mejia, B.~Moore, C.~Soppadandi, C.~Cambly,
  C.~M{\"u}llner, D.~Bowers, D.~Reiner, D.~Bakhvalov, D.~Zhao, D.~Voth, F.~Xue,
  F.~Silber-Chaussumier, J.~Bucek, J.~Southern, J.~Liu, J.~Himer, J.~Henning,
  K.~Smith, K.~Yang, K.~Kashyap, M.~Guy, M.~Colgrove, M.~Berg, P.~Battini,
  P.~Joshi, R.~Prasad, S.~Bhattacharya, S.~Caculo, S.~Reimbold, S.~Iyengar,
  V.~Smith, and Z.~Todorovski, ``{SPEC CPU: The next generation},'' in
  \emph{Proc. 53rd Int. Symp. Comput. Archit. (ISCA)}, 2026, pp. 671--687.

\bibitem{phansalkar2005similarity}
A.~Phansalkar, A.~Joshi, L.~Eeckhout, and L.~John, ``{Measuring Program
  Similarity: Experiments with SPEC CPU Benchmark Suites},'' in \emph{IEEE
  International Symposium on Performance Analysis of Systems and Software
  (ISPASS)}.\hskip 1em plus 0.5em minus 0.4em\relax IEEE, 2005, pp. 10--20.

\bibitem{phansalkar2007}
A.~Phansalkar, A.~Joshi, and L.~K. John, ``{Analysis of redundancy and
  application balance in the SPEC CPU2006 benchmark suite},'' in \emph{Proc.
  34th Int. Symp. Comput. Archit. (ISCA)}, 2007, pp. 412--423.

\bibitem{panda2018wait}
R.~Panda, S.~Song, J.~Dean, and L.~K. John, ``{Wait of a decade: Did SPEC CPU
  2017 broaden the performance horizon?}'' in \emph{Proc. IEEE Int. Symp. High
  Perform. Comput. Archit. (HPCA)}, 2018, pp. 271--282.

\bibitem{limaye2018spec}
A.~Limaye and T.~Adegbija, ``{A workload characterization of the SPEC CPU2017
  benchmark suite},'' in \emph{Proc. IEEE Int. Symp. Perform. Anal. Syst.
  Softw. (ISPASS)}, 2018, pp. 149--158.

\bibitem{li2026spec}
R.~Li, A.~Jacob, N.~J. Yadwadkar, and L.~K. John, ``{SPEC CPU2026:
  Characterization, representativeness, and cross-suite comparison},''
  arXiv:2605.03713v4, 2026.

\bibitem{kashyap2026epyc}
K.~Kashyap, R.~Ramanathan, and S.~Bhattacharya, ``{Performance characterization
  of SPEC CPU 2026 on AMD EPYC 9755 processor},'' in \emph{Proc. IEEE Int.
  Symp. Workload Characterization (IISWC)}, 2026, pp. 127--138.

\bibitem{alotoom2026fidelity}
D.~Al-Otoom and M.~Madhav, ``{Adaptation fidelity of SPEC CPU2026},'' in
  \emph{Proc. IEEE Int. Symp. Workload Characterization (IISWC)}, 2026, pp.
  683--687.

\bibitem{son2026llcdram}
S.~Son, J.~Kim, W.~Doh, and J.~H. Ahn, ``{SPEC CPU2026: LLC- and DRAM-Level
  Characterization for Memory-System Research},'' in \emph{2026 17th
  International Conference on Information and Communication Technology
  Convergence (ICTC)}.\hskip 1em plus 0.5em minus 0.4em\relax IEEE, Oct. 2026,
  pp. 298--299.

\bibitem{korn2007pagesize}
W.~Korn and M.~S. Chang, ``{SPEC CPU2006 sensitivity to memory page sizes},''
  \emph{ACM SIGARCH Computer Architecture News}, vol.~35, no.~1, pp. 97--101,
  Mar. 2007.

\bibitem{mccurdy2008tlb}
C.~McCurdy, A.~L. Cox, and J.~Vetter, ``{Investigating the TLB Behavior of
  High-end Scientific Applications on Commodity Microprocessors},'' in
  \emph{ISPASS 2008 - IEEE International Symposium on Performance Analysis of
  Systems and software}.\hskip 1em plus 0.5em minus 0.4em\relax IEEE, Apr.
  2008, pp. 95--104.

\bibitem{kwon2016ingens}
Y.~Kwon, H.~Yu, S.~Peter, C.~J. Rossbach, and E.~Witchel, ``{Coordinated and
  efficient huge page management with Ingens},'' in \emph{Proc. 12th USENIX
  Symp. Oper. Syst. Des. Implement. (OSDI)}, 2016, pp. 705--721.

\bibitem{panwar2019hawkeye}
A.~Panwar, S.~Bansal, and K.~Gopinath, ``{HawkEye: Efficient fine-grained OS
  support for huge pages},'' in \emph{Proc. 24th Int. Conf. Archit. Support
  Program. Lang. Oper. Syst. (ASPLOS)}, 2019, pp. 347--360.

\bibitem{panwar2018hugepages}
A.~Panwar, A.~Prasad, and K.~Gopinath, ``{Making Huge Pages Actually Useful},''
  in \emph{Proceedings of the Twenty-Third International Conference on
  Architectural Support for Programming Languages and Operating Systems}.\hskip
  1em plus 0.5em minus 0.4em\relax ACM, Mar. 2018, pp. 679--692.

\bibitem{specdocs2026}
{Standard Performance Evaluation Corporation}, ``{SPEC CPU 2026
  documentation},'' \url{https://www.spec.org/cpu2026/Docs/}, 2026.

\bibitem{eeckhout2002workload}
L.~Eeckhout, H.~Vandierendonck, and K.~De~Bosschere, ``{Workload design:
  selecting representative program-input pairs},'' in \emph{Proceedings.
  International Conference on Parallel Architectures and Compilation
  Techniques}.\hskip 1em plus 0.5em minus 0.4em\relax IEEE Comput. Soc, 2002,
  pp. 83--94.

\bibitem{joshi2006similarity}
A.~Joshi, A.~Phansalkar, L.~Eeckhout, and L.~John, ``{Measuring benchmark
  similarity using inherent program characteristics},'' \emph{IEEE Transactions
  on Computers}, vol.~55, no.~6, pp. 769--782, Jun. 2006.

\bibitem{hassan2020archindep}
M.~Hassan, C.~H. Park, and D.~Black-Schaffer, ``{Architecturally-Independent
  and Time-Based Characterization of SPEC CPU 2017},'' in \emph{2020 IEEE
  International Symposium on Performance Analysis of Systems and Software
  (ISPASS)}.\hskip 1em plus 0.5em minus 0.4em\relax IEEE, Aug. 2020, pp.
  107--109.

\bibitem{jolliffe2016pca}
I.~T. Jolliffe and J.~Cadima, ``{Principal component analysis: a review and
  recent developments},'' \emph{Philosophical Transactions of the Royal Society
  A: Mathematical, Physical and Engineering Sciences}, vol. 374, no. 2065, p.
  20150202, Apr. 2016.

\bibitem{vandierendonck2004subsetting}
H.~Vandierendonck and K.~De~Bosschere, ``{Experiments with subsetting benchmark
  suites},'' in \emph{IEEE International Workshop on Workload Characterization,
  2004. WWC-7. 2004}.\hskip 1em plus 0.5em minus 0.4em\relax IEEE, 2004, pp.
  55--62.

\bibitem{yi2006subsetting}
J.~Yi, R.~Sendag, L.~Eeckhout, A.~Joshi, D.~Lilja, and L.~John, ``{Evaluating
  Benchmark Subsetting Approaches},'' in \emph{2006 IEEE International
  Symposium on Workload Characterization}.\hskip 1em plus 0.5em minus
  0.4em\relax IEEE, Oct. 2006, pp. 93--104.

\bibitem{mytkowicz2007interpolation}
T.~Mytkowicz, P.~F. Sweeney, M.~Hauswirth, and A.~Diwan, ``{Time Interpolation:
  So Many Metrics, So Few Registers},'' in \emph{40th Annual IEEE/ACM
  International Symposium on Microarchitecture (MICRO 2007)}.\hskip 1em plus
  0.5em minus 0.4em\relax IEEE, 2007, pp. 286--300.

\bibitem{perfeventopen2026}
{The Linux man-pages project}, ``{perf\_event\_open(2) -- Linux manual page},''
  \url{https://man7.org/linux/man-pages/man2/perf_event_open.2.html}, 2026,
  linux man-pages 6.19.

\bibitem{tirumalasetty2021}
C.~Tirumalasetty, C.~C. Chou, N.~Reddy, P.~Gratz, and A.~Abouelwafa,
  ``{Reducing minor page fault overheads through enhanced page walker},''
  \emph{ACM Trans. Archit. Code Optim.}, vol.~19, no.~4, pp. 1--26, 2022.

\bibitem{haddadi2026pagefault}
A.~Haddadi, D.~Black-Schaffer, and C.~H. Park, ``{It’s Not the Storage:
  Exposing Linux Kernel Bottlenecks in Page Fault Handling on NVMe SSD-backed
  Systems},'' in \emph{2026 IEEE International Symposium on Performance
  Analysis of Systems and Software (ISPASS)}.\hskip 1em plus 0.5em minus
  0.4em\relax IEEE, Apr. 2026, pp. 125--136.

\bibitem{tsafrir2007interrupts}
D.~Tsafrir, ``{The context-switch overhead inflicted by hardware interrupts
  (and the enigma of do-nothing loops)},'' in \emph{Proceedings of the 2007
  workshop on Experimental computer science}.\hskip 1em plus 0.5em minus
  0.4em\relax ACM, Jun. 2007, p.~4.

\bibitem{valinor2026}
K.~Kanellopoulos, S.~Galanopoulos, K.~Sgouras, V.-P. Nitu, I.~Papalamprou,
  A.~K. Kakolyris, R.~Bera, D.~Masouros, D.~Soudris, and O.~Mutlu, ``{Valinor:
  Architectural support for fast, energy-efficient and programmable physical
  memory allocation},'' arXiv:2607.14789v1, 2026.

\bibitem{henning2000cpu2000}
J.~Henning, ``{SPEC CPU2000: measuring CPU performance in the New
  Millennium},'' \emph{Computer}, vol.~33, no.~7, pp. 28--35, Jul. 2000.

\bibitem{gove2007cpu2006}
D.~Gove, ``{CPU2006 working set size},'' \emph{ACM SIGARCH Computer
  Architecture News}, vol.~35, no.~1, pp. 90--96, Mar. 2007.

\bibitem{hebbar2019spec2017}
R.~Hebbar S~R and A.~Milenković, ``{SPEC CPU2017: Performance, Event, and
  Energy Characterization on the Core i7-8700K},'' in \emph{Proceedings of the
  2019 ACM/SPEC International Conference on Performance Engineering}.\hskip 1em
  plus 0.5em minus 0.4em\relax ACM, Apr. 2019, pp. 111--118.

\bibitem{singh2019memory}
S.~Singh and M.~Awasthi, ``{Memory Centric Characterization and Analysis of
  SPEC CPU2017 Suite},'' in \emph{Proceedings of the 2019 ACM/SPEC
  International Conference on Performance Engineering}.\hskip 1em plus 0.5em
  minus 0.4em\relax ACM, Apr. 2019, pp. 285--292.

\bibitem{mansi2022cbmm}
M.~Mansi, B.~Tabatabai, and M.~M. Swift, ``{CBMM: Financial Advice for Kernel
  Memory Managers},'' in \emph{Proc. USENIX Annu. Tech. Conf. (ATC)}, 2022, pp.
  593--608.

\bibitem{yasin2014}
A.~Yasin, ``{A top-down method for performance analysis and counters
  architecture},'' in \emph{Proc. IEEE Int. Symp. Perform. Anal. Syst. Softw.
  (ISPASS)}, 2014, pp. 35--44.

\bibitem{weaver2013}
V.~M. Weaver, D.~Terpstra, and S.~Moore, ``{Non-determinism and overcount on
  modern hardware performance counter implementations},'' in \emph{Proc. IEEE
  Int. Symp. Perform. Anal. Syst. Softw. (ISPASS)}, 2013, pp. 215--224.

\bibitem{das2019sok}
S.~Das, J.~Werner, M.~Antonakakis, M.~Polychronakis, and F.~Monrose, ``{SoK:
  The challenges, pitfalls, and perils of using hardware performance counters
  for security},'' in \emph{Proc. IEEE Symp. Secur. Privacy (S\&P)}, 2019, pp.
  20--38.

\bibitem{koala2025}
E.~Lamprou, E.~Williams, G.~Kaoukis, Z.~Zhang, M.~Greenberg, K.~Kallas,
  L.~Lazarek, and N.~Vasilakis, ``{The Koala benchmarks for the shell:
  Characterization and implications},'' in \emph{Proc. USENIX Annu. Tech. Conf.
  (ATC)}, 2025, pp. 449--464.

\end{thebibliography}

\end{document}